%% file: main.tex
\documentclass[sigconf]{acmart}

\usepackage{booktabs}
\usepackage{multirow}
\usepackage{siunitx}
\usepackage{xcolor}
\usepackage{amsmath}
\usepackage{subcaption}
\usepackage{microtype}
\newcommand{\method}{PreSight}

\graphicspath{{figures/}}

\setcopyright{none}
\acmConference[MHV '27]{ACM Mile-High Video Conference}{2027}{Denver, CO, USA}
\begin{document}

\title[PreSight: Multimodal Pre-Encoding for Video Coding]{PreSight: Single-Pass Multimodal Pre-Encoding\\for Fast Multi-Rate Video Coding}

\author{Ekrem {\c{C}}etinkaya}
\affiliation{%
  \institution{Yildiz Technical University}
  \country{Turkiye}}
\email{ekrem.cetinkaya@yildiz.edu.tr}

\input{sections/abstract}

\ccsdesc[500]{Information systems~Multimedia streaming}
\ccsdesc[500]{Computing methodologies~Image compression}
\ccsdesc[300]{Computing methodologies~Machine learning}

\keywords{video coding, fast encoding, pre-encoding, block partitioning, coding tools, VVC, VVenC, multimodal models, FiLM}

\maketitle

\input{sections/intro}
\input{sections/related}
\input{sections/method}
\input{sections/setup}
\input{sections/results}
\input{sections/conclusion}

\bibliographystyle{ACM-Reference-Format}
\bibliography{refs}

\end{document}

%% file: sections/abstract.tex
\begin{abstract}
Modern block-based video codecs owe much of their compression efficiency to recursive partition trees and specialized intra and inter coding tools, evaluated exhaustively through rate-distortion optimization (RDO). Exhaustive search makes encoding expensive, especially in adaptive bitrate streaming where each title is encoded into a multi-rate ladder. Most learning-based fast encoders embed predictors inside the RDO loop, repeating inference for every quality level and typically targeting block partitioning alone. We present \method{}, a codec-agnostic pre-encoding framework that moves joint partitioning and coding-tool decisions outside the encoder. A compact vision-language model analyzes each frame once to extract global scene context shared across the bitrate ladder, modulating a lightweight block-level convolutional network via Feature-wise Linear Modulation (FiLM) to produce conservative, calibrated search restrictions through a thin external interface. Because the interface operates on generic spatial cells and binary tool flags, it applies across block-based hybrid codecs. Experimental results on Versatile Video Coding (VVC) show that \method{} reduces encoding time by roughly 41\% at under 0.75\% BD-rate overhead in All-Intra coding and by roughly 31\% at 2.1\% BD-rate overhead in Random-Access coding.
\end{abstract}

%% file: sections/intro.tex
\section{Introduction}
\label{sec:intro}

Across successive hybrid video coding standards, from HEVC~\cite{sullivan2012hevc} and AV1~\cite{han2021av1} to Versatile Video Coding (VVC)~\cite{bross2021vvc}, compression gains have come primarily from deeper block partitioning and a growing set of intra and inter coding tools. Exhaustive rate-distortion optimization (RDO) over these choices dominates encoding runtime, and in adaptive bitrate (ABR) streaming the cost scales directly with the number of renditions in the encoding ladder.

Learning-based fast encoders typically embed decision trees or neural networks directly inside the encoder's recursive search loop~\cite{li2021deepqtmt,saldanha2022lgbm,tissier2023qtmtt,sun2024stranet}. While effective in isolated single-rate benchmarks, tight in-loop integration fits poorly with multi-rate streaming workflows. Inference must run again for every target quality rather than sharing visual analysis across the ladder, and most existing models prune block partitioning alone instead of addressing partitioning and optional coding tools jointly. Moreover, relatively few studies extend beyond intra-only coding to hierarchical inter coding, or measure end-to-end runtime fairly against built-in encoder speed presets.

We present \textbf{\method{}}, a decoupled pre-encoding framework that predicts joint partitioning and coding-tool restrictions before encoding begins. Rather than invoking a neural network inside the codec loop, \method{} analyzes each frame once on an accelerator and passes conservative search constraints through an external per-frame map. A compact, fine-tuned vision-language model first extracts global scene context that is shared across all ladder renditions. This context then conditions a lightweight block-level convolutional network via Feature-wise Linear Modulation (FiLM)~\cite{perez2018film}, combining frame-wide awareness with full-resolution local detail. Because the restriction interface relies only on spatial cell depths and binary tool permissions, the framework transfers across block-based codecs. We anchor our evaluation on VVC (VTM~\cite{vtm} and VVenC~\cite{wieckowski2021vvenc}) as the current state-of-the-art standardized codec across All-Intra and Random-Access modes.

Our main contribution is a codec-agnostic, two-stage pre-encoding framework that combines a single-pass multimodal frame guide with a FiLM-conditioned local block CNN. Running outside the encoder loop, it shares global frame analysis across multi-rate ladders to jointly prune block partitioning and coding tools.

%% file: sections/related.tex
\section{Related Work}
\label{sec:related}

Since recursive block partitioning accounts for most of the complexity in modern hybrid codecs, learning-based split predictors have been studied extensively~\cite{cetinkaya2021survey}. Yang et al.~\cite{yang2020lowcomplexity} and Saldanha et al.~\cite{saldanha2022lgbm} classify split decisions per coding unit using hand-crafted texture features and gradient-boosted trees. Moving directly to luma pixels, Li et al.~\cite{li2021deepqtmt} introduce DeepQTMT for multi-stage early exits, while Tech et al.~\cite{tech2021rdtcnn} train a CNN directly on rate-distortion-time costs. Tissier et al.~\cite{tissier2023qtmtt} combine CNN split-probability maps with decision-tree pruning, and Zhao et al.~\cite{zhao2023deepfusion} fuse multi-scale CNN features for intra partitioning. More recently, Sun et al.~\cite{sun2024stranet} propose STRANet with restriction-aware soft targets. To avoid recursive per-block inference, Feng et al. predict full CTU partition maps in a single pass for intra~\cite{feng2023partition} and inter coding~\cite{feng2025inter}. For the practical VVenC encoder, Taabane et al.~\cite{taabane2023vvenc} embed LightGBM split classifiers inside the \texttt{medium} preset, saving 23.7\% runtime at 0.52\% YUV BD-rate. Across these works, inference still executes inside the encoder per target quality and rarely covers optional coding tools jointly.

Couple of studies accelerate optional coding tools or exploit multi-rate ladders. Saldanha et al.~\cite{saldanha2021learning} and Dong et al.~\cite{dong2022fastintra} train classifiers to skip intra prediction modes such as MIP and ISP, while Saldanha et al.~\cite{saldanha2022transform} prune transform candidates. In multi-rate ABR streaming, Schroeder et al.~\cite{schroeder2015reuse} and {\c{C}}etinkaya et al.~\cite{cetinkaya2020fameml,cetinkaya2021fameml} reuse block structures from an already-encoded rendition to accelerate dependent qualities, which lowers search cost at the expense of sequential cross-rendition dependencies. Menon et al.~\cite{menon2022vca} move analysis outside the encoder but operate at frame and segment granularity rather than guiding block-level decisions.

Vision-language models have recently entered video compression primarily through semantic or generative coding~\cite{zhang2024cmvc}. Rather than generating text autoregressively, recent decision-model formulations~\cite{jev,djev,liquidai2026d1} repurpose compact multimodal backbones to emit calibrated classification probabilities in a single forward pass. Our global guide adopts this single-pass formulation directly: instead of decoding text, it projects the VLM's visual tokens into calibrated cell-level coding priors in one pass per frame, which then condition a lightweight local CNN via FiLM~\cite{perez2018film} to produce final block-level restrictions across intra and inter coding.

%% file: sections/method.tex
\section{The \method{} Framework}
\label{sec:method}

\begin{figure*}[t]
\centering
\includegraphics[width=0.97\textwidth]{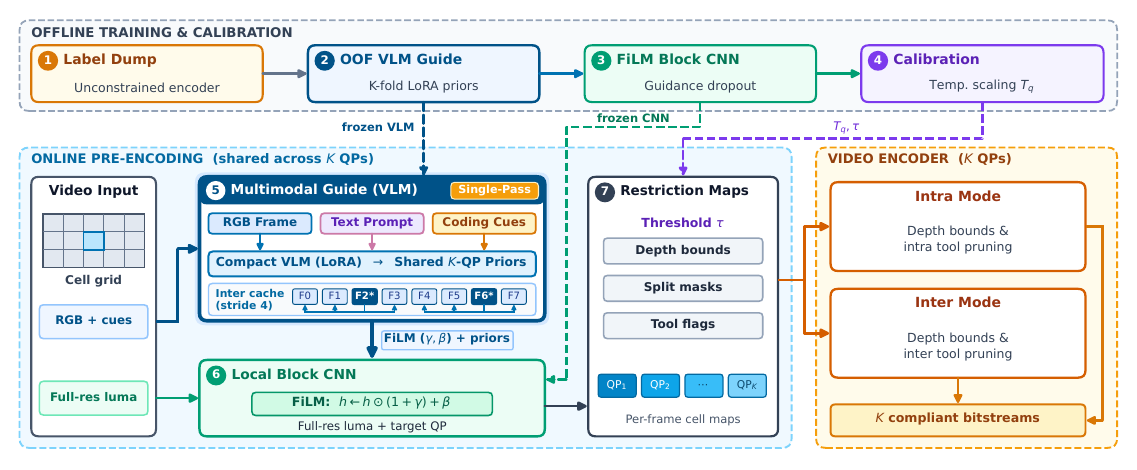}
\vspace{-2pt}
\caption{Overview of \method{} across offline training (Stages~1-4) and online pre-encoding (Stages~5-7), producing calibrated restriction maps across $K$ QPs.}
\vspace{-3pt}
\label{fig:arch}
\end{figure*}

Instead of placing neural inference inside the recursive rate-distortion optimization loop, \method{} performs content analysis once outside the encoder. A global multimodal frame guide extracts scene-wide context and conditions a lightweight local block CNN, which predicts calibrated search restrictions on a regular spatial cell grid for every target quantization parameter (QP). Because these restrictions express only cell-level depth bounds, split directions, and binary tool permissions, the same pipeline adapts across block-based codecs by swapping only the output heads and a thin encoder hook. Figure~\ref{fig:arch} illustrates the complete offline training and online pre-encoding pipeline.

\subsection{Cell-Level Interface and Calibrated Restrictions}
\label{sec:interface}
We discretize each video frame onto a uniform grid of $16{\times}16$ pixel cells. This cell size divides each $128{\times}128$ coding tree unit (CTU) into an $8{\times}8$ subgrid matching the three stride-2 downsampling stages of our local CNN, giving fine enough spatial granularity to track block boundaries and tool usage without making the grid unwieldy. Each cell $c$ predicts discrete classification targets describing the final coding units covering $c$ at a given QP.
\begin{itemize}\setlength{\itemsep}{1pt}\setlength{\topsep}{2pt}
  \item \textbf{Partitioning.} Quadtree depth $q \in \{0,\dots,4\}$, multi-type tree depth $m \in \{0,\dots,3\}$, and split direction $d \in \{\text{none}, \text{H}, \text{V}, \text{both}\}$ following the VVC QTMT structure~\cite{huang2021block}.
  \item \textbf{Intra coding tools.} Binary usage flags for intra sub-partitions (ISP), matrix-weighted intra prediction (MIP), and joint coding of chroma residuals (JCCR)~\cite{pfaff2021intra}, alongside low-frequency non-separable transform (LFNST) and explicit multiple transform selection (MTS)~\cite{zhao2021transform}.
  \item \textbf{Inter coding tools.} A binary flag indicating whether intra modes should be tested in inter slices, plus five VVC inter tools covering affine motion with subblock temporal merging, geometric partitioning (GPM), merge with motion vector difference (MMVD), symmetric motion vector difference (SMVD), and adaptive motion vector resolution (AMVR)~\cite{chien2021motion,bross2021vvc}.
\end{itemize}
Other block-based standards reuse the same grid by changing only the output heads, such as predicting quadtree depth alone over $64{\times}64$ CTUs for HEVC~\cite{sullivan2012hevc}.

Raw network logits are temperature-scaled~\cite{guo2017calibration} per question on validation clips. This calibration ensures that a single confidence threshold $\tau \in (0,1)$ controls the speed--quality trade-off consistently across models. Given $\tau$, each cell is converted into conservative search constraints. For quadtree depth, we retain the shortest contiguous interval $[a_c, b_c]$ whose probability mass is at least $\tau$. For multi-type tree depth, we choose the smallest cap $M_c$ whose cumulative probability reaches $\tau$. Split directions and binary coding tools stay enabled unless their predicted probability drops below $1-\tau$. During encoding, a candidate coding unit covering multiple cells takes the union of their permissions. Specifically, it uses the widest depth interval, the largest multi-type tree cap, and the logical OR of allowed split directions and tools. Taking the union guarantees that a candidate is never pruned if any covered cell still needs it. When a tool is ruled out across all covered cells, the encoder skips its RDO search completely.

\subsection{Multimodal Guide and FiLM-Conditioned CNN}
\label{sec:model}
The global guide of \method{} adapts Qwen3.5-0.8B~\cite{qwen35} using rank-16 LoRA~\cite{hu2022lora} and a spatial readout head in \texttt{bfloat16} precision. It processes a downscaled $960{\times}540$ RGB frame, which is exact half-scale 1080p. This scale preserves the 16:9 aspect ratio and aligns each cell to an $8{\times}8$ downscaled patch while cutting visual tokens and GPU latency by roughly $4\times$ relative to full 1080p. The projected visual tokens are concatenated with 15 cheap per-cell texture statistics. In inter coding, we also append five frame-difference statistics together with temporal layer $\text{TId}$ and reference distance $\Delta\text{POC}$. Crucially, the vision-language backbone executes \emph{once per frame} independent of the target QP to produce a shared frame representation. Compact QP-conditioned readout heads then project those shared features into calibrated cell priors for all ladder QPs in parallel.

Adjacent inter frames inside a group of pictures (GOP) share nearly identical global layout and semantics. For I-frames, both in All-Intra streams without inter frames and at GOP boundaries in Random-Access coding, the guide always runs a dedicated intra-mode pass without borrowing visual tokens from other frames. For inter-coded frames, we introduce \emph{stride-4 temporal sharing}, denoted \texttt{s4}, which runs the VLM backbone on only one of every four inter frames within a GOP. Each remaining inter frame reuses the cached visual tokens of the nearest sampled frame and pairs them with its own frame-difference statistics and GOP metadata, cutting inter guide latency by more than half. Although our Random-Access experiments use hierarchical B-frames, the same stride-based sharing applies directly to P-frames in low-delay configurations, while All-Intra streams or stride-1 operation simply run one VLM pass per frame.

Downscaling to half resolution blurs the fine edges and local texture needed for exact block splits. We therefore pair the guide with a lightweight local CTU CNN that inspects each full-resolution $128{\times}128$ luma block. This 7-layer $3{\times}3$ network uses BatchNorm and GELU across three spatial downsampling stages with 16 to 64 channels and a QP embedding, totaling 0.37M parameters in intra mode. In inter coding, the network also receives the co-located nearest-reference luma block, the signed frame difference, and temporal metadata embeddings, bringing the size to 0.39M parameters. The guide's calibrated cell priors form a context vector $c$ that a two-layer MLP maps to channel-wise FiLM parameters after each stage $k$,
\begin{equation}
h_k \leftarrow h_k \odot \bigl(1 + \gamma_k(c)\bigr) + \beta_k(c).
\label{eq:film}
\end{equation}
The FiLM layers are zero-initialized so optimization starts from the unguided CNN baseline, and a $1{\times}1$ output head fuses local CNN features, QP embeddings, context units, and guide priors.

If the local CNN trains on in-sample guide predictions, it over-relies on the guide and loses accuracy on unseen video. We prevent this through out-of-fold cross-fitting---using 3-fold intra and 4-fold inter guides on training clips and the full guide on validation and test clips---together with 20\% guidance dropout during CNN training. In intra coding, the local CNN observes luma only whereas the RGB guide sees chroma. We therefore apply a targeted weight-space edit~\cite{takehi2026weightspace} rewiring the least-important head unit, modifying 193 weights with zero retraining, to route the guide's JCCR chroma prediction directly to the output without disturbing partition logits. For VTM intra coding, we reuse the VVenC-trained guide directly to avoid slow VTM label generation.

\subsection{Encoder Integration}
\label{sec:interfaces}
Integrating \method{} into a target encoder requires only two thin hooks, an offline label dumper that records final cell-level decisions during unconstrained encoding and an online reader that loads per-frame restriction maps before coding each frame. We implement both hooks in VTM-24.0~\cite{vtm} and VVenC~1.14~\cite{wieckowski2021vvenc} for All-Intra coding, and extend VVenC for Random-Access coding so maps can be loaded in arbitrary out-of-order coding order. When fed unconstrained maps, our modified encoders produce byte-identical bitstreams with under 0.2\% runtime overhead, and all restricted bitstreams pass standard VTM decoding verification. In VVenC Random-Access coding, our hook constrains block depths and active inter tools while leaving early-skip termination intact, because disabling early skip propagates prediction errors across hierarchical reference frames, as shown in Section~\ref{sec:res_ra}.

%% file: sections/setup.tex
\section{Experimental Setup}
\label{sec:setup}

Although \method{} applies to block-based codecs generally, we focus our evaluation on VVC as the state-of-the-art standard with the broadest partition and tool search space. We test both VTM-24.0 and VVenC~1.14, alongside a compact HEVC verification on HM-18.0 across six sequences. Table~\ref{tab:setup} summarizes our datasets, encoder configurations, baselines, and timing hardware.

\begin{table}[t]
\caption{Experimental setup summary.}
\label{tab:setup}
\centering\scriptsize
\setlength{\tabcolsep}{3.5pt}
\renewcommand{\arraystretch}{1.08}
\begin{tabular}{lp{6.20cm}}
\toprule
Component & Configuration \\
\midrule
Primary codecs & VTM-24.0, VVenC~1.14 \texttt{medium}, 1-thread (PerceptQPA, MCTF, BIM off), AI (\texttt{IP=1}) \& RA (\texttt{IP=32}). \\
Cross-codec ref. & HEVC HM-18.0 All-Intra (partitioning, 6 sequences). \\
Video & 1080p ($1920{\times}1080$), 8-bit 4:2:0, QPs $\{22, 27, 32, 37\}$. \\
Test set & 22 unseen BVI-AOM scenes~\cite{nawala2024bviaom}, with all 20 overlapping productions excluded from training and validation. \\
AI data & Train: Xiph~\cite{xiph}, UVG~\cite{mercat2020uvg}, AOM CTC, and 190 BVI-DVC~\cite{ma2021bvidvc} scenes. Test: 8 frames/scene + 64f check. \\
RA data & 144 train, 16 val, and 22 test clips (32f = 1 GOP, zero overlap), tested at 32f (3 seeds) and 64f (2 GOPs) with a shared I-slice model. \\
Baselines & Unmodified VVenC presets (\texttt{faster}, \texttt{fast}, \texttt{fast --CTUSize 128} in RA, \texttt{medium}, \texttt{slow}) and unmodified VTM-24.0 / HM-18.0 anchors. \\
Hardware & Intel Core i9-14900 and RTX~4000 Ada (20\,GB), using a 3.0\,GHz pinned CPU island (3 or 6 cores) with interleaved execution. \\
\bottomrule
\end{tabular}
\end{table}

All headline comparisons evaluate the full \method{} pipeline on the 22 unseen BVI-AOM test scenes with strict scene-level separation from training and validation. We compare \method{} directly against unmodified encoder anchors and built-in speed presets, and we include a focused ablation without multimodal guidance (an unguided local CNN trained on identical splits and seeds) to isolate the VLM guide's contribution. In Random Access, all learned configurations share the same I-slice model so B-frame effects are measured cleanly. Timed encodes run on a frequency-locked CPU core set under mutual exclusion, with verified clock drift under 0.7\% and unconstrained patched binaries matching unmodified anchors within 0.2\% wall time. We interleave competing runs per sequence and QP, reporting encode-only time saving $\Delta T_{\text{enc}}$, end-to-end total saving $\Delta T_{\text{tot}}$ (including guide and CNN latency for 1-QP and 4-QP ladders), luma (Y) and YUV BD-rate~\cite{bjontegaard2001}, 3-seed means $\pm$ SD, and paired $t$-tests with Wilcoxon signed-rank tests.

%% file: sections/results.tex
\section{Experimental Results}
\label{sec:results}

This section evaluates \method{} as a unified pre-encoding framework against unmodified encoder anchors and built-in speed presets. We first report All-Intra and Random-Access results, then isolate the effect of multimodal guidance in a dedicated ablation, and finally analyze inference latency and multi-rate scaling.

\begin{table*}[t]
\caption{All-Intra performance across VVenC~1.14, VTM-24.0, and HM-18.0.}
\label{tab:vvc_ai}
\centering\scriptsize
\setlength{\tabcolsep}{5.2pt}
\begin{tabular}{llccccccl}
\toprule
Encoder & Method / Operating Point & Seeds & $\Delta T_{\text{enc}}$ (\%) & $\Delta T_{\text{tot,4QP}}$ (\%) & BD-rate Y (\%) & BD-rate YUV (\%) & Notes \\
\midrule
\multirow{6}{*}{VVenC 1.14}
  & Built-in \texttt{faster} & -- & 91.46 & 91.46 & +15.29 & +14.94 & 1.22\,s/f \\
  & Built-in \texttt{fast} & -- & 65.16 & 65.16 & +3.70 & +3.68 & 5.45\,s/f (0.057 BD/pt) \\
  & Built-in \texttt{slow} & -- & $-$129.10 & $-$129.10 & $-$0.93 & $-$1.05 & 42.93\,s/f \\
  & \textbf{\method{}} ($\tau{=}0.95$ / $0.90$) & 1 & 19.70 / 27.84 & -- & +0.097 / +0.235 & -- & 11.5$\times$ / 6.7$\times$ lower BD vs.\ presets \\
  & \textbf{\method{}} ($\tau{=}0.80$) & 3 & \textbf{40.56 $\pm$ 0.11} & \textbf{39.53} & \textbf{+0.646} & -- & \textbf{3.6$\times$ lower BD vs.\ presets (22/22)} \\
  & \textbf{\method{} (per-question $\tau_q$)} & 3 & \textbf{43.65 $\pm$ 0.30} & -- & \textbf{+0.708} & +0.826 & 3.5$\times$ lower BD vs.\ presets \\
\midrule
\multirow{2}{*}{VTM-24.0}
  & \textbf{\method{}} ($\tau{=}0.90$) & 1 & 28.97 & -- & +0.276 & -- & Interleaved vs.\ unmodified anchor \\
  & \textbf{\method{}} ($\tau{=}0.80$) & 1 & \textbf{41.19 $\pm$ 8.88}$^{\dagger}$ & \textbf{41.05} & \textbf{+0.729} & \textbf{+0.610} & Interleaved (12.4\,h, drift $-$0.6\%) \\
\midrule
HM-18.0 & \textbf{\method{}} ($\tau{=}0.80$) & 3 & \textbf{59.5} & \textbf{58.4} & \textbf{+0.40} & -- & Cross-codec HEVC reference \\
\bottomrule
\multicolumn{8}{l}{\scriptsize $^{\dagger}$SD across test scenes (1 seed); other $\pm$ values are 3-seed SD. Anchors: VVenC \texttt{medium} 16.95\,s/f, VTM-24.0 173.5\,s/f, HM-18.0 7.86\,s/f.}
\end{tabular}
\end{table*}

\begin{figure*}[t]
\centering
\includegraphics[width=0.95\textwidth]{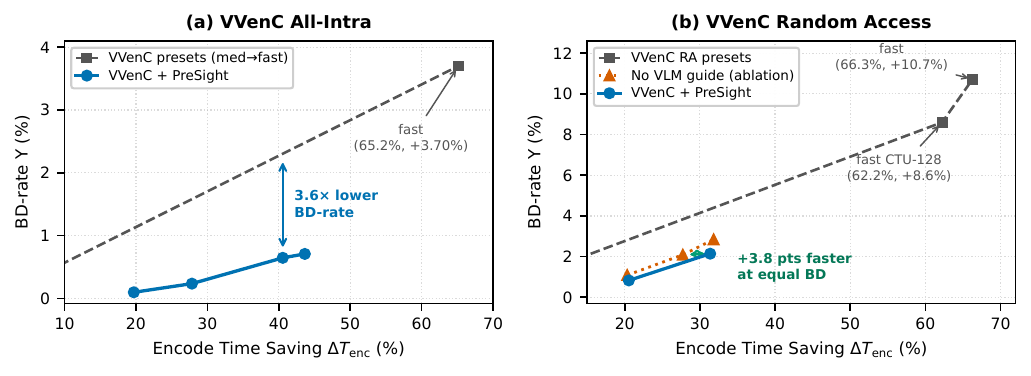}
\caption{VVenC~1.14 encode time saving vs.\ BD-rate~Y for (a)~All-Intra and (b)~Random Access.}
\label{fig:pareto}
\end{figure*}

\subsection{All-Intra Coding}
\label{sec:res_ai}
Table~\ref{tab:vvc_ai} and Fig.~\ref{fig:pareto}(a) summarize All-Intra performance across VVenC~1.14, VTM-24.0, and HM-18.0. Relative to VVenC's built-in \texttt{medium}-to-\texttt{fast} speed curve, \method{} operates far below the preset frontier. At roughly 41\% encode saving ($\tau{=}0.80$), it incurs only +0.65\% BD-rate~Y. This represents 3.6$\times$ less BD-rate loss than linear interpolation between \texttt{medium} and \texttt{fast}, and \method{} wins on every test scene (22/22). Tighter thresholds push this advantage to 6.7$\times$ at $\tau{=}0.90$ and 11.5$\times$ at $\tau{=}0.95$. Tuning per-question thresholds $\tau_q$ by relaxing ISP, JCCR, and chroma LFNST to $\tau{=}0.7$ lifts saving to 43.7\% with minimal quality impact. Coding all 64 frames instead of every 8th leaves both speed and BD-rate virtually unchanged.

Most of this advantage over coarse encoder presets comes from making fine-grained, block-specific partition and tool decisions jointly. Adding tool pruning on top of partitioning alone accounts for +9.3~pts of speedup on VTM and +17.5~pts on VVenC. On VTM-24.0, a 12.4-hour interleaved run against the unmodified anchor confirms 41.2\% encode saving (41.1\% end-to-end across a 4-QP ladder) at +0.73\% BD-rate~Y. Keeping codec-version and test-set differences in mind, this operating point sits squarely within published in-loop fast-VVC ranges~\cite{saldanha2022lgbm,tissier2023qtmtt,sun2024stranet} and improves on VVenC's in-loop LightGBM baseline~\cite{taabane2023vvenc} at tighter thresholds. Applying the exact same framework to HEVC All-Intra on HM-18.0 achieves 59.5\% encode saving at +0.40\% BD-rate~Y, confirming cross-codec transfer.

\subsection{Random-Access Coding}
\label{sec:res_ra}

\begin{table*}[t]
\caption{VVenC~1.14 Random-Access comparison without and with \method{}.}
\label{tab:vvc_ra}
\centering\scriptsize
\setlength{\tabcolsep}{5.5pt}
\begin{tabular}{llccccc}
\toprule
Setting & VVenC~1.14 Configuration & $\Delta T_{\text{enc}}$ (\%) & $\Delta T_{\text{tot,4QP}}$ (\%) & $\Delta T_{\text{tot,1QP}}$ (\%) & BD-rate Y (\%) & BD/pt (Y) \\
\midrule
\multirow{4}{*}{Without \method{}}
  & \texttt{medium} (anchor) & 0.00 & 0.00 & 0.00 & 0.00 & -- \\
  & \texttt{fast --CTUSize 128} & 62.23 & 62.23 & 62.23 & +8.60 & 0.138 \\
  & \texttt{fast} (CTU 64) & 66.28 & 66.28 & 66.28 & +10.72 & 0.162 \\
  & \texttt{faster} & 85.28 & 85.28 & 85.28 & +24.60 & 0.288 \\
\midrule
\multirow{3}{*}{With \method{}}
  & \texttt{medium} + \textbf{\method{}} ($\tau{=}0.95$) & 20.55 & 16.12 & 8.81 & \textbf{+0.83} & \textbf{0.040} \\
  & \texttt{medium} + \textbf{\method{}} ($\tau{=}0.90$, 3-seed) & \textbf{31.37 $\pm$ 0.23} & 27.42 $\pm$ 0.40 & 20.06 $\pm$ 0.36 & \textbf{+2.14 $\pm$ 0.07} & 0.068 \\
  & \texttt{medium} + \textbf{\method{} \texttt{@s4}} (32f / 64f) & \textbf{31.56 / 31.51} & \textbf{28.41 / 29.20} & \textbf{24.90 / 25.93} & \textbf{+2.16 / +2.20} & 0.068 / 0.070 \\
\bottomrule
\multicolumn{7}{l}{\scriptsize Anchors: VVenC \texttt{medium} 485.2\,s (32f, 4 QPs) and 990.4\,s (64f, 4 QPs). \texttt{@s4} runs the VLM guide on 1 of every 4 B-frames.}
\end{tabular}
\end{table*}

Before training inter models, an oracle study on three diverse clips showed why inter pre-encoding cannot mirror intra pruning. Enabling early-skip termination (\texttt{skip\_stop}) alongside CU depth bounds degrades full-oracle BD-rate~Y to +10.62\% (up to +17.03\% on \emph{BlueSky}) at 78.2\% saving. Halting CU recursion early on reference B-frames introduces motion-predictor errors that propagate down the hierarchical GOP reference chain. Dropping \texttt{skip\_stop} cuts oracle BD-rate loss nearly in half to +5.68\% at 73.8\% saving (0.077 BD/pt). This clean oracle beats VVenC's built-in \texttt{fast --CTUSize 128} (63.1\% / +8.54\%) and \texttt{fast} (68.8\% / +10.09\%). All learned RA models therefore omit \texttt{skip\_stop}, and validation policies keep Affine enabled to protect quality.

Table~\ref{tab:vvc_ra} and Fig.~\ref{fig:pareto}(b) report our Random-Access results. At $\tau{=}0.95$, \method{} saves 20.6\% encode time at only +0.83\% BD-rate~Y (0.040 BD/pt). At $\tau{=}0.90$, it achieves 31.4\% encode saving at +2.14\% BD-rate~Y across three random seeds. Stride-4 temporal sharing (\texttt{@s4}, running the VLM on one of every four B-frames) cuts guide latency by more than half while shifting BD-rate by just 0.02~pts, reaching 28.4\% end-to-end 4-QP saving at 32 frames. Extending the horizon from 32 frames (1~GOP) to 64 frames (2~GOPs) produces negligible drift ($\le$0.04~pts BD-rate and $\le$0.05~pts encode saving), and all verification bitstreams pass VTM decode MD5 checks. Relative to VVenC's built-in RA \texttt{fast} presets, \method{} achieves 2.1$\times$--3.5$\times$ better BD-rate efficiency per point of time saved.

\subsection{Ablation: Effect of Multimodal Guidance}
\label{sec:res_ablation}
To isolate the contribution of the multimodal VLM guide inside \method{}, we compare the full framework against an ablated variant without the VLM guide (a parameter-matched local CNN trained on identical splits and seeds) and against zeroing guidance at inference (\texttt{@blank}). In All-Intra coding, where local CTU pixels already contain most spatial texture cues, multimodal guidance yields a modest but statistically significant speedup: +1.37~pts on VVenC ($p{=}0.006$, 17/22 scenes; +1.91~pts with the 193-weight JCCR chroma bypass) and +1.28~pts on interleaved VTM (41.19\% vs.\ 39.91\% at equal BD-rate, $p{=}0.0016$, 20/22 scenes).

In Random-Access coding, global scene context plays a much larger role because hierarchical inter partitioning depends on broader motion and structure. Adding the VLM guide raises offline QT-depth AUROC from 0.882 to 0.942 across 11.5M test cells. In timed 32-frame encodes ($\tau{=}0.90$, 3 seeds), \method{} cuts BD-rate~Y by a quarter compared to the unguided ablation, from +2.84\% down to +2.14\% ($p{=}0.0498$), while zeroing guidance at inference (\texttt{@blank}) worsens BD-rate~Y to +3.44\%. When we tighten the unguided variant to $\tau{=}0.92$ to match \method{}'s BD-rate (+2.09\% vs.\ +2.16\%, $p{=}0.83$), \method{} \texttt{@s4} delivers +3.84~pts more encode saving (19/22 scenes, $p{=}0.0003$) and +2.07~pts more end-to-end 4-QP total saving including all VLM and CNN overhead (16/22 scenes, $p{=}0.023$).

\begin{figure*}[t]
\centering
\includegraphics[width=0.91\textwidth]{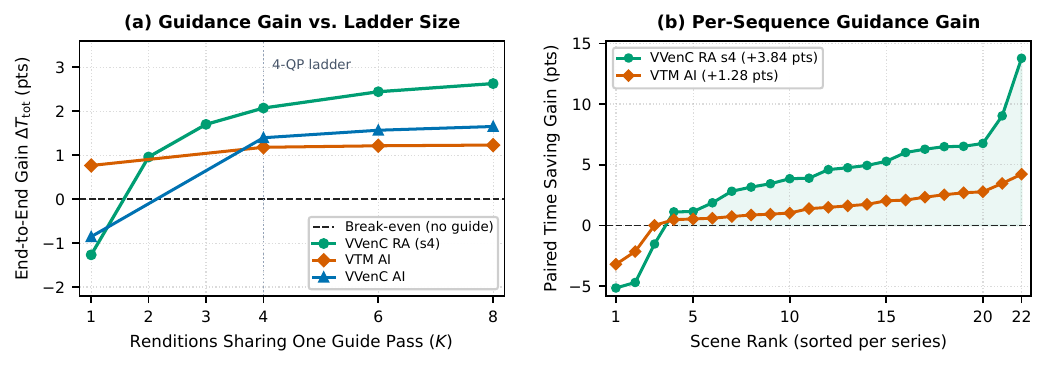}
\vspace{-2pt}
\caption{(a)~End-to-end guidance gain vs.\ ladder size $K$. (b)~Per-sequence paired guidance gains across test scenes.}
\vspace{-3pt}
\label{fig:breakeven}
\end{figure*}

\subsection{Inference Cost, Scaling, and Scene Behavior}
\label{sec:res_cost}

\begin{table}[t]
\caption{RTX~4000 Ada inference latency and multi-rendition scaling ($K{=}4$ QPs).}
\label{tab:latency}
\centering\scriptsize
\setlength{\tabcolsep}{3.8pt}
\begin{tabular}{lcccc}
\toprule
Pipeline & Guide & Guide/QP & CNN/QP & Cores / \\
 & (ms/f) & (ms/f, 4QP) & (ms/f) & 1 GPU$^\dagger$ \\
\midrule
VVC AI (unlocked CPU) & 148 & 37.0 & 17 & 183 / 1{,}891$^{\star}$ \\
VVC AI (3.0\,GHz island) & 214 & 53.5 & 21 & 134 / 1{,}375$^{\star}$ \\
VVenC RA (64f, full pass) & 134 & 33.5 & 20 & 46 \\
\textbf{VVenC RA (64f, \texttt{s4} share)} & \textbf{59} & \textbf{14.8} & \textbf{20} & \textbf{77} \\
\bottomrule
\multicolumn{5}{l}{\scriptsize $^\dagger$Single-threaded cores fed by one RTX~4000 Ada (4-QP). $^{\star}$VVenC / VTM.}
\end{tabular}
\end{table}

Table~\ref{tab:latency} reports isolated inference timings on an RTX~4000 Ada GPU. In All-Intra coding, roughly 60\% of guide latency goes to CPU texture extraction and image preprocessing rather than the GPU VLM forward pass itself. Under \texttt{s4} sharing in Random Access, total guide latency drops from 134\,ms/f to 59\,ms/f (14.8\,ms/f/QP over a 4-QP ladder), leaving CPU texture statistics (33\,ms/f) as over half the remaining guide cost.

Figure~\ref{fig:breakeven}(a) shows how the multimodal guide amortizes across ladder size $K$ in strictly serial execution. Against the unmodified encoder, \method{} is faster end-to-end across all encoders from $K{=}1$. Relative to the unguided ablation, the extra guide cost pays off immediately on VTM AI ($K{=}1$), by $K{=}2$ on VVenC RA \texttt{s4}, and by $K{\approx}2\text{--}3$ on unlocked VVenC AI. In pipelined multi-rate transcoding farms where one GPU feeds many CPU encoder threads in parallel, a single RTX~4000 Ada sustains roughly 77 VVenC RA (\texttt{s4}), 183 VVenC AI, or 1{,}891 VTM CPU cores.

\begin{table}[t]
\caption{Representative test sequences and characteristics.}
\label{tab:seqs}
\centering\scriptsize
\setlength{\tabcolsep}{3.0pt}
\begin{tabular}{llccc}
\toprule
Sequence & Content (Class) & bpp & QT & AI / RA Gain \\
\midrule
\emph{FireS18} & Flames on black (fire) & 0.03 & 1.5 & +3.5 / +13.8 \\
\emph{LifeUntouchedS15} & Macro, shallow DoF (smooth) & 0.10 & 1.9 & +1.7 / +9.0 \\
\emph{LiftingOffS7} & Balloons over crowd (detail) & 0.20 & 2.0 & +1.5 / +6.8 \\
\emph{WipeHDRS11} & Butterfly on leaves (smooth) & 0.06 & 1.7 & +2.7 / +6.5 \\
\emph{SkateboardingS5} & Marble close-up (texture) & 0.51 & 2.2 & +4.2 / +3.2 \\
\emph{WaterS81} & Backlit sea waves (water) & 0.44 & 2.9 & $-$3.2 / +3.4 \\
\emph{Waterfall} & Waterfall, rocks (water) & 0.78 & 3.0 & +2.1 / $-$4.7 \\
\emph{ForestLake} & Lake, forest, clouds (water) & 0.62 & 2.3 & +0.6 / $-$5.2 \\
\bottomrule
\multicolumn{5}{l}{\scriptsize bpp and mean QT depth at QP~32; AI/RA Gain = paired VLM saving (pts).}
\end{tabular}
\end{table}

Finally, Fig.~\ref{fig:breakeven}(b) and Table~\ref{tab:seqs} illustrate how gains vary across content. In intra coding, BD-rate overhead tracks scene bitrate tightly (Spearman $\rho \approx -0.95$): smooth, low-bitrate sequences (such as fire, smoke, and dark scenes) are more sensitive to pruning than richly textured clips. Multimodal guidance yields its strongest gains on structured or shallow-depth scenes (\emph{FireS18}, \emph{SkateboardingS5}, \emph{LifeUntouchedS15}, \emph{LiftingOffS7}), while trailing slightly on a small minority of stochastic water sequences (\emph{WaterS81} in AI; \emph{ForestLake}, \emph{Waterfall} in RA).

%% file: sections/conclusion.tex
\section{Conclusion}
\label{sec:conclusion}

We presented \method{}, a codec-agnostic pre-encoding framework that moves joint block-partitioning and coding-tool decisions outside the encoder's rate-distortion loop. By pairing a single-pass multimodal frame guide with a compact FiLM-conditioned local CTU CNN, \method{} shares global visual analysis across multi-rate bitrate ladders and, in inter coding, temporally across adjacent frames. Evaluated primarily on VVC across both VTM-24.0 and VVenC~1.14 (alongside a cross-codec verification on HEVC HM-18.0), \method{} cuts All-Intra BD-rate loss by 3.6$\times$ relative to VVenC's built-in speed presets, achieves 2.1$\times$--3.5$\times$ better BD-rate efficiency than built-in Random-Access presets with stable 2-GOP behavior, and confirms through ablation that multimodal guidance delivers its largest rate-distortion and multi-rate speedup gains in inter coding.

Several practical directions remain for future work. While global guidance provides a reliable gain in intra coding, its larger payoff appears in inter coding; pushing learned inter speedups beyond roughly 32\% toward built-in \texttt{fast} preset speeds will require extending guidance to finer motion-search parameters beyond block depth and tool masks. In addition, moving the CPU texture-statistics stage onto the GPU would remove over half of the remaining \texttt{s4} guide latency, and extending evaluation to multi-threaded encoders, 4K HDR content, JVET CTC, and additional standards such as AV1 will further validate decoupled pre-encoding in production streaming pipelines.